\documentclass{scrartcl}

\usepackage[english]{babel}
\usepackage[numbers,square,sort&compress]{natbib}
\usepackage{graphicx}
\usepackage{amsmath,amssymb,amsfonts}
\usepackage{xurl}
\usepackage{csquotes}
\usepackage{subcaption}

\usepackage{xcolor}
\usepackage{listings}

\usepackage[
    colorlinks=true,
    linkcolor=black,
    citecolor=black,
    urlcolor=blue,
    pdftitle={A Simulation Framework for Evaluating the Signs of Life Approach in Population Censuses},
    pdfauthor={Rainer Schnell and Severin V. Weiand},
    pdfsubject={Signs of Life, Census Methodology},
    pdfkeywords={census, signs of life, overcount, overcoverage, simulation, register census, administrative database},
    pdfcreator={LaTeX},
    pdfdisplaydoctitle=true
    ]{hyperref}
\title{A Simulation Framework for Evaluating the Signs of Life Approach in Population Censuses}
\author{
    Rainer Schnell\thanks{Corresponding author: rainer.schnell@uni-due.de}
    \and Severin V. Weiand\\
    \parbox{\textwidth}{
        \centering
        \small Research Methodology Group, University of Duisburg-Essen, Germany
    }
 }

\date{\today}

\begin{document}

\maketitle

\begin{abstract}
European countries are currently transitioning to fully register-based censuses. A proposed component for detecting coverage errors in registers is the signs-of-life (SoL) approach, which is used to classify residency based on administrative signals. The main problem SoL should address is assessing the size of the outmigrated population that did not deregister correctly. Empirical studies of SoL performance are rare. We propose a simple simulation framework to support the design and implementation of the SoL approach for register-based censuses. As an application of the suggested framework, we investigate the impact of key simulation parameters on the performance of a classification approach for identifying emigrants based on SoL. Specifically, we examine how the number of emigrants, the number of registers generating SoL signals, and the probability of generating a signal affect classification performance. Performance is evaluated using accuracy and the resulting coverage error.
\end{abstract}


\section{Introduction}

To reduce costs, fulfil ever-increasing requirements, and reduce the respondent burden, National Statistical Institutes (NSIs) are increasingly shifting from traditional censuses to using administrative registers \citep{UnitedNationsStatisticsDivision2022}. The goal of such a transition is a fully register-based census instead of a complete field enumeration. For example, in the 2000 census round, 3 European countries conducted a register-based census \citep[p. 9]{UNECE2008}, whereas in the 2020 census round, 11 European countries relied entirely on registers \citep[p. 21]{UNECE2026}.

In a register-based census, administrative and statistical registers are linked to obtain census-relevant information about every individual in the country \citep{UnitedNationsStatisticsDivision2022}. However, register data may be outdated and may contain records about individuals no longer living at the registered address, or even in the country. Furthermore, registers can also be incomplete and miss information on individuals. Missing or incorrect links due to register linkage may also occur, especially when a country does not have a population-covering national identification system \citep{UnitedNationsStatisticsDivision2022,SchnellWeiand2026d}.

These issues cause further problems regarding the population definition used for the census. Problems arise especially when the definition of usual residence is used, which is the recommended population definition of the United Nations \citep[p. 161]{UnitedNations2025} and the EU (1260/2013, Art. 3(1)). 
The problem can be divided into two subproblems: first, identifying whether an individual lives in a country, and second, identifying the place of usual residence.

To address the first problem, NSIs increasingly adopt the signs-of-life (SoL) approach. The basic idea is to collect the life signs (signals) an individual had in the country during a certain period before the census day. Based on decision rules for these signals, individuals are then classified as residents of the country or not \citep{UnitedNationsStatisticsDivision2022}. In its simplest form, this can be achieved by counting signals and applying a threshold.

Systematic empirical studies examining the feasibility and limitations of the SoL approaches appear to be largely lacking. Existing research primarily consists of proof-of-concept studies and applications to specific use cases. Large-scale experiments are costly, while real-world applications remain relatively rare. Simulation studies therefore offer a valuable way to investigate the potential and limitations of register-based census approaches systematically.

\section{Current Use}

Discussions about the SoL approach started after the 2010 census round \citep{Tiit2015, GibbShrosbree2014}. In the 2020 census round, some countries implemented the approach, at least partially. In the following, a brief description of the implementation of the SoL approach for a subset of countries will be given.\footnote{The UN currently does not keep a full list of countries applying the SoL approach. Because many technical NSI publications are in local languages and some NSIs use the SoL only for quality assessment, a full list could not be compiled. Countries considered but not presented in more detail were Austria, Lithuania, Slovenia, Slovakia, Poland, Czechia, Malta, Singapore, Sweden, Norway, and Finland.} The SoL implementations described below were selected to demonstrate common problems and solutions concerning the SoL approach.

The SoL is not tied to a register-based census. For example, Denmark conducted its first register-based census in 1981 but does not implement the SoL. Instead, it relies on selective incentives for correct registration and deregistration, along with high data-quality standards for its registers. Additionally, Denmark uses the registered population concept instead of usual residency \citep{StatisticsDenmark2024}. Like Denmark, Sweden does not use SoL for census estimates, but only to assess register coverage errors. In contrast, Czechia performed a combined census and used the SoL to identify census survey non-respondents.

\subsection{Estonia} \label{sec:estonia}

Statistics Estonia has implemented one of the most advanced SoL methodologies to date. The approach was applied to the whole population of the 2021 register-based census \citep{StatisticsEstonia2022}. A wide variety of signal sources were used, including the health insurance information system, the medical subscription register, electricity contracts, and the education information system \citep{StatisticsEstonia2022}.

An individual is classified as a resident by a residency index \citep{Tiit2017,MaasingTiitVahi2017,StatisticsEstonia2022}.
All signals from a single year are combined and weighted by the probability of belonging to an actual resident. The weights are based on the overall number of detected residents and non-residents from the previous year \citep{MaasingTiitVahi2017}.
Furthermore, the residency index considers an individual's residential history in the classification. Individuals above a certain threshold are then classified as residents and form the census population.

Evaluations of the 2014 residence index show \citep[p. 2]{StatisticsEstonia2021} that, on average, an individual emits 4--5 signals/year (unweighted signals), originating from 27 different sources \citep[p. 4]{StatisticsEstonia2021}. About 60\% of the registered population emits 3--5 signals/year, 10\% emits zero, and about 5\% emits only one signal/year. Furthermore, only about 2\% exceed seven signals/year. Another analysis shows that the number of registers for which an individual produces a signal is highly dependent on sex and age \citep[p. 16--17]{Maasing2015}. Classification errors are most prominent in the 23--30 age group \citep[p. 30]{Maasing2015}.

Although the Estonian implementation can be considered a leading example of a SoL approach, some details should be noted, as they limit the implementation to the specific register setup in Estonia. First, some data sources allow identification not only of residency but also of location, for example, where a person purchased a medication. Multiple pieces of location information are combined to determine the place of usual residence \citep{StatisticsEstonia2022}. Second, the Estonian implementation uses not only signal frequency but also signal accuracy in identifying residency and the place of usual residence within the country. This specific SoL approach requires an annual update of the population count and, therefore, continuous integration of data from all registers involved in the census. Achieving this level of precision will be difficult with a decennial census model. 

\subsection{Spain}

After the combined 2011 Census, Spain undertook its first register-based census in 2021. The population count was based on the population dataset (Padrón), established in 1996 \citep{InstitutoNacionaldeEstadistica2025}. SoL was used to correct the population count. The implementation relied mainly on the tax, insurance and beneficiaries registers as well as the labour register.  In addition, smaller registers such as the register of foreigners or university enrolments \citep[p. 88]{UnitedNationsStatisticsDivision2022} were also used. 

The pre-census test revealed major problems with the small number of signals certain subsets of the population generate, primarily children and homemakers outside the labour force. Thus, SoL was applied at the household level. Hence, a signal from one household member is sufficient to classify all household members as residents. Otherwise, several million people would have been removed from the register, particularly women, with the number rising with age and foreign nationals being affected more than Spanish nationals \citep[p. 18]{InstitutoNacionaldeEstadistica2025}.

Even when aggregating at the household level, no signal could be detected within one year for about 1.5\% of the population (700\,000 of 47 million; \cite[18]{InstitutoNacionaldeEstadistica2025}). Hence, SoL was applied only to specific subgroups of the population that are especially prone to registration errors: foreigners and centenarians (due to errors in death certificates). Again, signals were aggregated at the household level. These SoL rules caused only minor corrections to the population estimate: -0.7\% (foreigners), +0.13\% (Spaniards), and +0.03\% (total; \cite[23]{InstitutoNacionaldeEstadistica2025}).

\subsection{Italy}

In 2018, Italy switched from the combined 2011 Census to a continuous yearly census. As in Spain, not all census information originated from registers, but partially from a 1\% sample of the population. However, the population estimate was fully register-based \citep{ChieppaCibellaBernardini2021,InstitutoNacionaldeEstadistica2025}. In total, more than 50 registers are used for the SoL, such as labour, education, tax, earnings, benefits, permits to stay, and flat rentals and sales \citep{ChieppaCibellaBernardini2021}. This large number of registers allowed observation of monthly SoL patterns, such as seasonal workers or students living near the university during term time. However, the approach still failed to clearly identify non-residents.

A signal could be detected for 1\,235\,943 individuals not registered in the resident register (N=59\,730\,422 records), whereas no signal could be detected for 1\,096\,850 individuals (1.84\%). A further 422\,545 individuals (0.71\%) have only episodic signals \citep[p. 22]{BernardiniChieppaTamburrano2024}. Signals were compared to the 1\% census survey, revealing that 55\% of people without signals within one year responded to the survey at their registered address.\footnote{Depending on the subgroup, the response rate for people with strong signals was about 90--95\% \citep[p. 25]{BernardiniChieppaTamburrano2024}.} Further statistical analysis revealed problematic groups in general, but it was not possible to find good predictors for non-response \citep{BernardiniChieppaTamburrano2024}.

In the 2020 Census, cases with no signals were addressed by applying several additional rules, especially based on observed signals from other household members (similar to Spain), conditional on age and municipality type \citep[p. 10]{Istat2021}. Furthermore,  Italy distinguished between direct and indirect signals. The former are signals that are \enquote{activities performed by individuals from which a durable period of time (e.g., a year) and a place can be clearly identified} \citep[p. 21]{BernardiniChieppaTamburrano2024}.

\subsection{Ireland}

The 2022 Irish census was a traditional census that used only administrative data to compile address lists and impute missing values \citep{CentralStatisticsOffice2025}. However, Ireland established a separate system, IPEADS (Irish Population Estimates from Administrative Data Sources), which uses administrative data combined with SoL to produce annual population estimates.

In the last published IPEADS iteration (2023),\footnote{\url{https://www.cso.ie/en/releasesandpublications/fp/fp-ipeads/irishpopulationestimatesfromadministrativedatasources2023/}} 11 registers were used to derive the usual residence count within one year. Furthermore, 8 data sources were used to derive the usual place of residence. The data were especially used to determine whether adult children aged 18 or older still live with their parents.

The IPEADS population estimates differed in total by 2.9\% to the 2022 census estimates (149\,923 of 5\,183\,900; \cite[31]{CentralStatisticsOffice2025}).
For males aged 25 to 34 years, the IPEADS estimates were about 10\% higher than the census \citep[p. 32]{CentralStatisticsOffice2025}.

An enhanced SoL methodology for IPEADS is used in the PECADO (Population Estimates Compiled from Administrative Data Only) project \citep{Dunne2020}. PECADO uses a dual system estimator (DSE) to estimate the SoL coverage error.  For this, a potential population covering register is employed as a second list \citep{DunneZhang2024}. The second list cannot be used for the initial SoL estimate. In the project, the driving licence register with regular licence renewals (every 10 years) was the second list. Post-stratification was applied to account for heterogeneity in licence ownership \citep{DunneZhang2024}. Comparisons of the PECADO with the 2011 and 2016 censuses show overestimation of 5.2\% and 6.3\% \citep[p. 16]{DunneZhang2024}.

Although it's appealing as an equivalent to a post-enumeration survey (PES), the DSE has drawbacks. First, population-covering signal-generating registers are rare. The driving licence register is obviously not population-covering, so SoL estimates for under-18-year-olds had to be considered error-free \citep{DunneZhang2024}. Second, signals have to be missing at random given covariates. Third, the already limited number of registers suitable for the SoL is effectively reduced, making SoL estimates less accurate.

\subsection{Latvia}

Lativa developed the SoL in their census model after the 2011 census \citep{Cerina2025}. From 2012 to 2024, a single logistic regression was used to estimate the population's residency status \citep{Cerina2025}. The model comprises 206 binary predictors from 11 institutional data sources, such as education, labour, health, and social insurance \citep[p. 8]{AinareLibertsZukula2023}. However, the large number of indicators results from using binary indicators for demographic characteristics (mostly taken from the population register). About 25\% of indicators are administrative signals, some of which are split into dummy variables, such as a monthly employment indicator. Some of these indicators concern rare events, such as two indicators for participants in the  Chernobyl Nuclear Power Plant accident \citep[p. 35--42]{AinareLibertsZukula2023}.

Parameters were estimated using 2011 Census data. With a Nagelkerke pseudo-$R^2$ of 0.61 \citep[p. 16]{AinareLibertsZukula2023} and an overall accuracy of  86\% \citep[p. 27]{AinareLibertsZukula2023}, the model fits well. However, the impact of the SoL on population estimates was small.

The same parameters were used in subsequent years and were not updated, so the model was discontinued in 2024 due to declining accuracy. In 2025, the model was replaced by the SoL-logit model, a joint model that splits SoL and a demographic component \citep{Cerina2025}. The model uses 12 data sources, now including city transport tickets. However, the methodological details have not yet been published.

\section{Methods}

The overview of current uses shows that the SoL is already applied in several European countries, and all countries face common problems. We analyse the effect of these problems on the population estimate using a simulation model. Because each country has different preconditions and slightly different SoL implementations, we chose a simple, country-independent two-step hurdle model.

The model focuses on the SoL's primary objective: separating residents and non-residents in the registered population using several registers. In the first step, the total number of signals for each individual is simulated. In the second step, individuals are classified as residents or non-residents using logistic regression. Finally, the classification error is analysed. We explain the model in more detail below; the corresponding code is in the Appendix.

\subsection{Model Design}

The current applications of SoL described above demonstrate that the number of signals depends on the types of available registers. Furthermore, there are certain subpopulations that generate more signals that others. For example, people in the labour force most likely will generate more signals than economically inactive population.

The number of signals may be simulated through a microsimulation \citep{Odonoghue2021} with conditional probabilities of generating signals per subpopulation given a register setup \citep{SchnellWeiand2023}. In a microsimulation, all individuals in a population are simulated as records with a set of attributes. The attributes are used in predicting transition probabilities for the attributes in the next iteration of the simulation. In this context, microsimulation has multiple disadvantages as it depends on country specific database details and is difficult to parametrise.  

Therefore, a more parsimonious approach is used: simulating subpopulation-specific probabilities through distributional modelling. Assume a population of size $P$ consisting of two classes, residents $R$ and non-residents $E$, so that $N_P=N_R+N_E$.  For each individual $i$, the total number of signals $S_i$ is the sum of signals in all $k$ registers. The registers may be correlated. To model the correlation among the registers, a single latent correlation factor $r$ is used. We assume that $r$ does not depend on residency. Thus, for example, the number of generated signals for employed people does not depend on whether the person is a resident (as long as they are in the register).

\clearpage

We simulate $r$ through a one-factor representation of correlated latent Gaussian variables for every individual $i$ and register $j$:
\begin{equation}
U_{ij}=\sqrt{r}\,Z_i+\sqrt{1-r}\,\varepsilon_{ij}\,,
\end{equation}
where
\begin{equation}
Z_i\sim\mathcal{N}(0,1)\,, \qquad \varepsilon_{ij}\sim\mathcal{N}(0,1)\,.
\end{equation}
In this representation, $Z_i$ is the person-specific factor and $\varepsilon_{ij}$ is the mutually independent register-specific factor. The coefficient $r$ states the share of variance originating from $Z_i$. The larger $r$ is, the more the signals in the given register configuration depend on which subpopulation an individual belongs to ($Z_i$). This construction produces standard normally distributed latent variables $U_{ij}$ with pairwise correlation $r$ across registers for each individual. Taking the square root of $r$ ensures that the variance of $U_{ij}$ remains 1.

Given $ U_{ij} $, corresponding binary signals are generated. Although registers may generate more than one signal per person in the reference period (e.g., 12 signals for income tax per year), most registers generate at most one signal per year.\footnote{Simulation models with an additional Poisson or negative binomial distribution to simulate the number of signals per register were both finally dismissed because their parameters could not be empirically justified.} 
In the given configuration, registers with more than one signal per year can be simulated as a series of individual registers (e.g., as 12 individual monthly income tax registers). However, such configurations imply specifying a high signal correlation $r$.

Registers can have different predictive power for determining residency, as the distinction between direct and indirect signals in Italy and the Estonian weighting procedure empirically demonstrates.  Such register-specific levels of accuracy were not simulated, as they are again highly dependent on the register setup. Instead, the model's global parameters $\pi_R$ and $\pi_E$ represent the probability that residents and non-residents, respectively, generate a signal in the given register setup. It must be noted that a key assumption of the SoL approach is that these group-specific probabilities differ. Hence, the probability of a resident generating a signal must be higher than the probability of a registered non-resident in the country ($\pi_E < \pi_R$).\footnote{The model may be enhanced by further dividing the group. For example, non-residents may be divided into individuals that performed some activity in the country within the reference period, and legacy records that did not. The former have $\pi_E > 0$, whereas the latter have $\pi_E = 0$. For simplicity and because appropriate data for estimating parameters were unavailable, this was not implemented.}

In the model, a signal is detected if the individual- and register-specific variable $U_{ij}$ exceeds the group-specific probability threshold $\pi_g$. To obtain this threshold, $\pi_g$ is first converted from a uniform distribution into the corresponding upper-tail quantile of the standard normal distribution by
\begin{equation}
c_g=\Phi^{-1}(1-\pi_g)\,,
\end{equation}
where $\Phi^{-1}$ denotes the inverse of the standard normal cumulative distribution function. Based on this threshold, the individual- and register-specific signal $R_{ij}$ is
\begin{equation}
R_{ij}=\begin{cases}
    1 & \text{if } U_{ij}>c_g\\
    0 & \text{otherwise.}
\end{cases}
\end{equation}
\noindent Since every register has the same weight, the sum of signals $S_i$ can be used for classifying residency:
\begin{equation}
    S_i=\sum_{j=1}^k R_{ij}\,.
\end{equation}
This also implies that the average signal sum per group $g$ is the inclusion probability times the number of registers:
\begin{equation}
    \mathbb{E}\left[\frac{\sum_{i= 1}^P S_i\cdot \textbf{1}\{g_i=g\}}{N_g}\right] = \pi_g \cdot k\,.
\end{equation}

For classification a logistic regression classifier \citep{James2021} predicting $P(g_i=R\mid S_i)$ is used.
The classifier is trained on a pre-classified sample of size $n_\mathrm{train}$ from the population. In practice, training data must be generated by empirically verifying each sample individual's residency status through fieldwork, which can introduce classification errors. For the simulation, error-free training data was assumed. The training data was  sampled without replacement and weighted by the inverse of $S_i$, since cases with low $S_i$ are more relevant for the classifier. Comparisons with simple random sampling showed that the classifier performed better under this sampling design.

As the population contains substantially fewer non-residents than residents, a conventional threshold of $0.5$ may be inappropriate. Thus, given predictions for the training sample, the probability threshold with the highest accuracy 
\begin{equation}
    \text{accuracy} = \frac{\text{true positive} + \text{true negative}}{P}
\end{equation}
is determined using grid search. This threshold is then applied to the entire population.\footnote{Accuracy performed best as the objective function compared to fixed false positive rates and Matthews correlation coefficient. }

\subsection{Parametrisation}

SoL will be essential for correcting coverage errors \citep{SoellnerKoerner2022}. The German census model is planned to be similar to the Austrian model \citep{StatisticsAustria2024}, which uses the SoL approach in connection with a residency analysis. In such a residency analysis, all registered individuals with zero signals in the reference period are contacted by mail to clarify whether they are residents. Hence, the SoL is not used as a fully automatic approach but as a filtering step.

The German census must be accomplished without a fully functioning national ID system, which requires linking registers through record linkage using quasi-identifiers such as names or addresses. In a simulation study of such linkages, we demonstrated that a high number of false-negative links can be expected \citep{SchnellWeiand2026d}. In the context of the SoL, linkage errors imply that an individual's signals are missing or that they are assigned to someone else. Hence, linkage errors affect $S_i$ and can be specific to subpopulations. This effect is known as linkage bias, where some subpopulations (for example, foreigners \cite{DharmawimalaChristenZiyadSchnellLamVidanageRanbaduge2026a}) receive different estimates due to linkage errors. At the population level, linkage error affects $\pi_R$ and $\pi_E$.  Linkage bias also influences $r$, where the direction depends on which subpopulation is more affected.

The review above of current SoL uses shows that the number of available registers seems limited to about 20 to 50. To test the effect of increasing the register count on classification success, experiments were run in sequential steps up to $k=80$ ($k\in \{5, 10, 20, 30, 40, 50, 60, 70, 80\}$).  The current draft for the 2031 census act contains 10 registers \citep[p. 108--110]{BMI2026RegisterCensus}. These 10 registers result from 45 signal-generating administrative processes. Some of these processes may generate multiple signals per year, directly or indirectly. Hence, we assume the number of registers for the current draft act is about $k=50$. However, due to the dependencies mentioned, including multiple signals per year will increase the correlation.

We expect $\pi_R > 0.6$ to be implausible for any country, since this would imply that a resident generates a signal in more than 60\% of the registers on average. Even $\pi_R > 0.2$ might be difficult to obtain with most registers. For example, the empirical numbers from Estonia (see Section \ref{sec:estonia}) result in $\pi_R=4.5/27 \approx 0.17$. The kind of registers in the current German draft act suggest that even lower rates of $\pi_R$ can be expected. Therefore, we assume $\pi_R=0.1$ as an optimistic assumption, corresponding to an average of 5 signals per individual per year. 

Because empirical evaluations of the SoL are rarely published, estimating $\pi_E$ is difficult. However, since the intention here is a general SoL framework, the general conditions necessary for SoL can be studied by simulation. Therefore, values for $\pi_E$ are chosen depending on $\pi_R$, considering $\pi_E < \pi_R$.  

To keep the simulation simple, the registered population size is fixed at $P = 80\,000\,000$. The non-resident population size was set in 5 steps ($N_E \in \{0.5M, 1.0M, 1.5M, 2.0M,$ $ 2.5M\}$). Since the population estimate from the last German census (2022) was about 2.5 million lower than the population estimate from the continuous population statistics \citep{GrobeckerSchmollinger2025}, the chosen range for $N_E$ corresponds to 20\%, 40\%, 60\%, 80\%, and 100\% of the population correction in 2022. Because of ongoing technical register modernisations, the difference between the 2031 Census population estimate and the continuous population statistics may be smaller in 2031. Hence, we consider 40\% ($1M$) as the most likely figure.

Under current jurisdiction, a maximum of 20\,000 respondents is permitted for data collection experiments concerning official statistics.  Participation in methodological surveys will most likely have to be voluntary. In the German Microcensus, where respondents are legally obliged to provide information, the household-level nonresponse rate was 7.1\% in 2024 \citep{Destatis2026}. Therefore, higher nonresponse rates and higher costs for a study intended to validate a SoL approach have to be anticipated.  These costs would arise from repeated contact attempts, additional efforts to establish respondents' actual residency status, further enquiries and, where legally applicable, administrative measures to enforce reporting obligations. Given the federal structure of official statistics in Germany, a genuinely thorough investigation of substantially more than 10\,000 cases therefore appears difficult to implement in practice. Hence, $n_{\mathrm{train}}=10\,000$ cases were chosen as the training sample size. In addition, our sensitivity analyses using larger sample sizes did not improve classification results.

As membership in administrative registers vary across subpopulations such as children, employees, retirees, and homemakers, administrative signals are correlated. Three correlation levels ($r \in \{0.1, 0.3, 0.5\}$) were studied. A correlation of $r=0.1$ represents an optimistic scenario that is difficult to achieve in most countries. When using few registers (small $k$), design flaws of an SoL will become obvious, as for $r > 0.5$ certain subpopulations are entirely excluded from the registers. However, when $k$ is increased by including frequent signals from the same source (e.g., monthly income), $r>0.5$ becomes possible. 

\subsection{Dependent variables}

\begin{figure}
    \centering
    \includegraphics[width=0.5\linewidth]{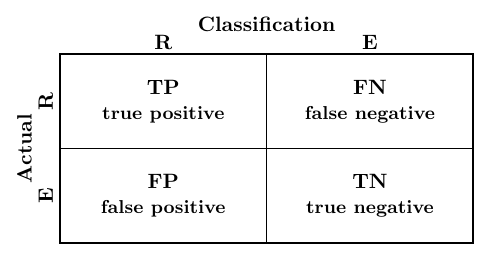}
    \caption{Definition of classification results.}
    \label{fig:confusion}
\end{figure}

For each person $i$, the sum of signals $S_i$ is used to classify the person as belonging to $R$ or $E$. The resulting classification table (see Figure \ref{fig:confusion}) defines the classification results.

Two measures are used to assess the classification performance of the SoL approach. The first is the relative error reduction (RER), expressed as a percentage, which quantifies the improvement in classification accuracy relative to a baseline classifier. It is defined as
\begin{equation}
    RER = \frac{\text{accuracy}-\text{accuracy}_0}{1-\text{accuracy}_0}\, ,
\end{equation}
where
\begin{equation}
    \text{accuracy}_0 = \frac{P-N_E}{P}\,.
\end{equation}
Since $P$ denotes the population size and $N_E$ the (smaller) number of non-residents, $\text{accuracy}_0$  represents the accuracy of a naive classifier that always predicts the majority class (residents). RER measures the proportion of the baseline classification error that is eliminated by the SoL approach. An RER of $0$ indicates no improvement over the baseline, whereas an RER of $1.0$ corresponds to perfect classification.

The coverage error CE assesses the net error in the estimated resident population resulting from the SoL classification. It is defined as
\begin{equation}
    \text{CE} =\frac{\text{FP} - \text{FN}}{P}\,,
\end{equation}
where FP denotes the number of actual residents incorrectly classified as non-residents by the SoL approach, FN denotes the number of actual non-residents incorrectly classified as residents, and P represents the total population. Positive CE values indicate an undercount of the resident population. Census accuracy targets are rarely set and published. For example, in the survey of NSIs in the UNECE countries, only 4 of 40 responding countries reported that they set and published an accuracy target for the 2020 census round \citep[p. 75]{UNECE2026}. Germany has a published target equivalent to $\text{CE}=0.005$ \citep{DestatisZensus2022QB2024}.

To account for random variation, each experimental condition was replicated 100 times. All results reported are based on the mean number of classification errors per condition across all replications.

\subsection{Computational Details}
To reduce runtime, the number of registers $k$ was not simulated as an independent factor. Instead, intermediate classification results for each step of $k$ were calculated up to the maximum number of registers ($k=80$). We consider the slight underestimation of variance resulting from this implementation detail to be negligible.

The simulation ran on a server under Ubuntu 22.04, equipped with an AMD EPYC 7713 processor (64 cores, 128 threads, 3.67 GHz max clock speed) and 1 TB of RAM. The program used R 4.6.2 \citep{R2026}. The total wall-clock execution time was approximately 45 hours.

\begin{figure}
    \centering
    \includegraphics[width=0.9\linewidth]{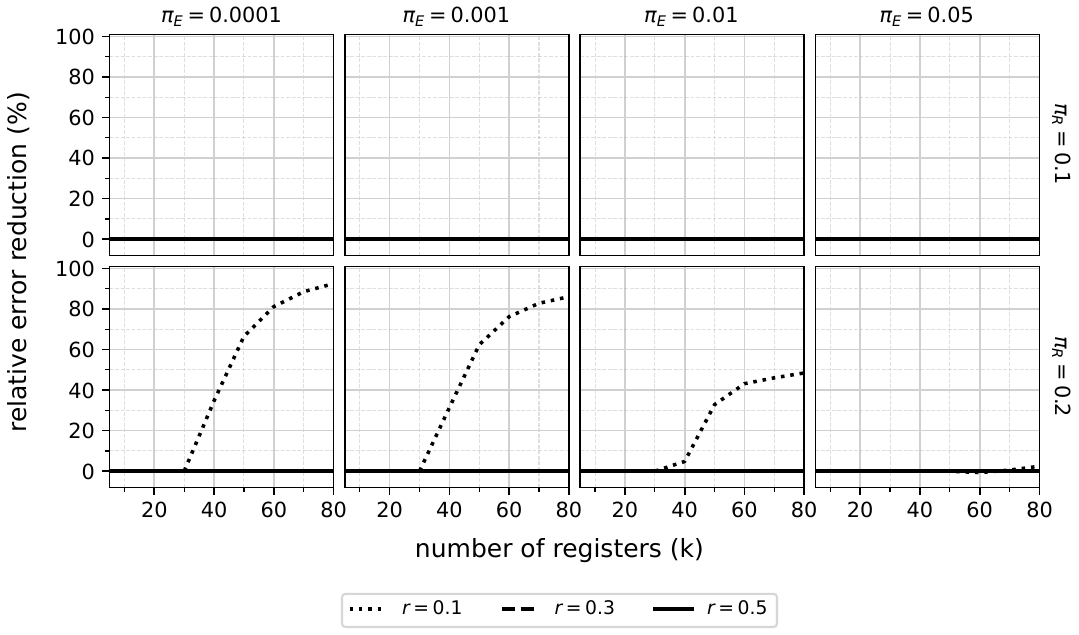}
    \caption{Relative reduction of error (RER) with $N_E=1\,000\,000$ and low $\pi_R$.}
    \label{fig:RERlow}
\end{figure}
\section{Results}

Figure \ref{fig:RERlow} presents RER for $\pi_R \in \{0.1, 0.2\}$, considered plausible values for most countries. It strongly suggests that the classifier cannot detect non-residents when $ \pi_R=0.1$, even with an exceptionally low $\pi_E = 0.0001$. When $\pi_R = 0.2$, non-residents can only be detected with $\pi_E\leq 0.01$, $k>40$ and $r=0.1$. In particular, when the correlation is higher, non-residents cannot be detected. Considering that $r=0.3$ is plausible for most countries, the results suggest that an automatic correction using the SoL is not possible with $\pi_R \leq 0.2$.

\begin{figure}
    \centering
    \includegraphics[width=1\linewidth]{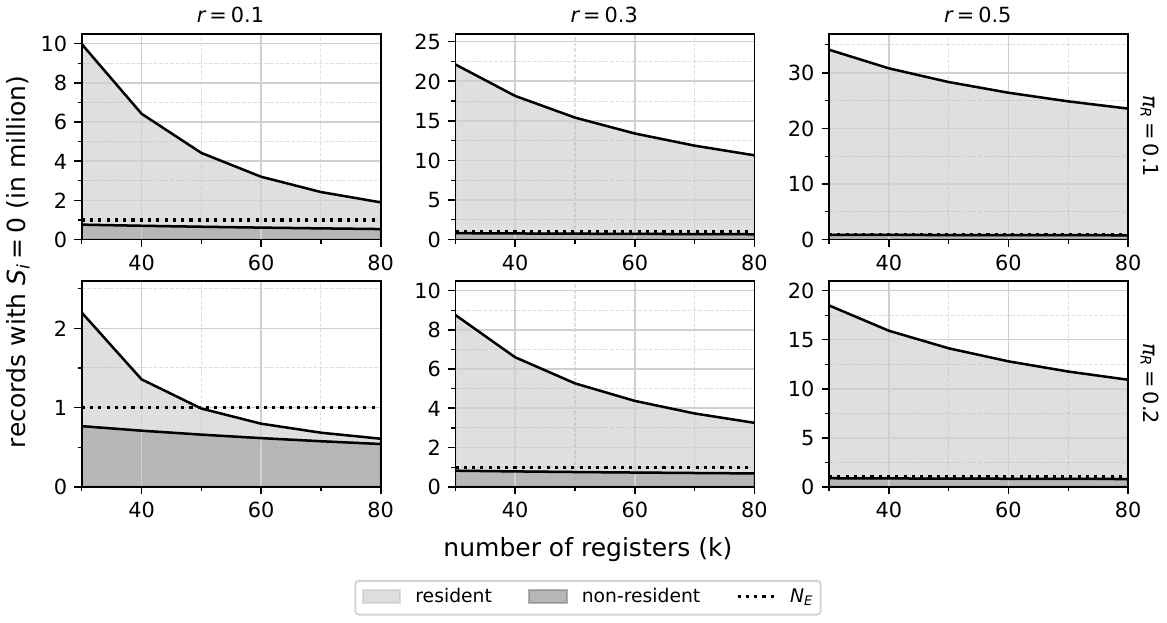}
    \caption{Records with zero signals for $\pi_E=0.01$.}
    \label{fig:S0}
\end{figure}

As discussed, Germany does not rely on automatic classification. As no methodological details are published yet, we assume that all cases with $S_i>0$ are classified as residents, and cases with $S_i=0$ are manually classified using a residency analysis. Figure \ref{fig:S0} shows the expected size of the residency analysis for $\pi_E=0.01$.\footnote{Other values for $\pi_E$ are not shown because the size of the residency analysis is dominated by the number of residents. Hence, the numbers only differ slightly.}
Experiments with $k<30$ were excluded as the size of the residence analysis increases exponentially. For example, with $r=0.3, \pi_R=0.1$, and $k=10$, about 50\% of the total population has no signals.
The results indicate that a large proportion of the total population must be mailed within the residency analysis, especially when $k$ is low and $r$ is high. For Germany ($r=0.3; k=50$), about 5--15 million people must be contacted by mail, of whom about 750\,000 records (5--15\%) are non-residents. Therefore, the simulation results agree with the estimates of the German NSI's residency analysis test (about 10 million people) \citep{WojcikSoellner2025}.

\begin{figure}[t]
    \centering
    \includegraphics[width=1\linewidth]{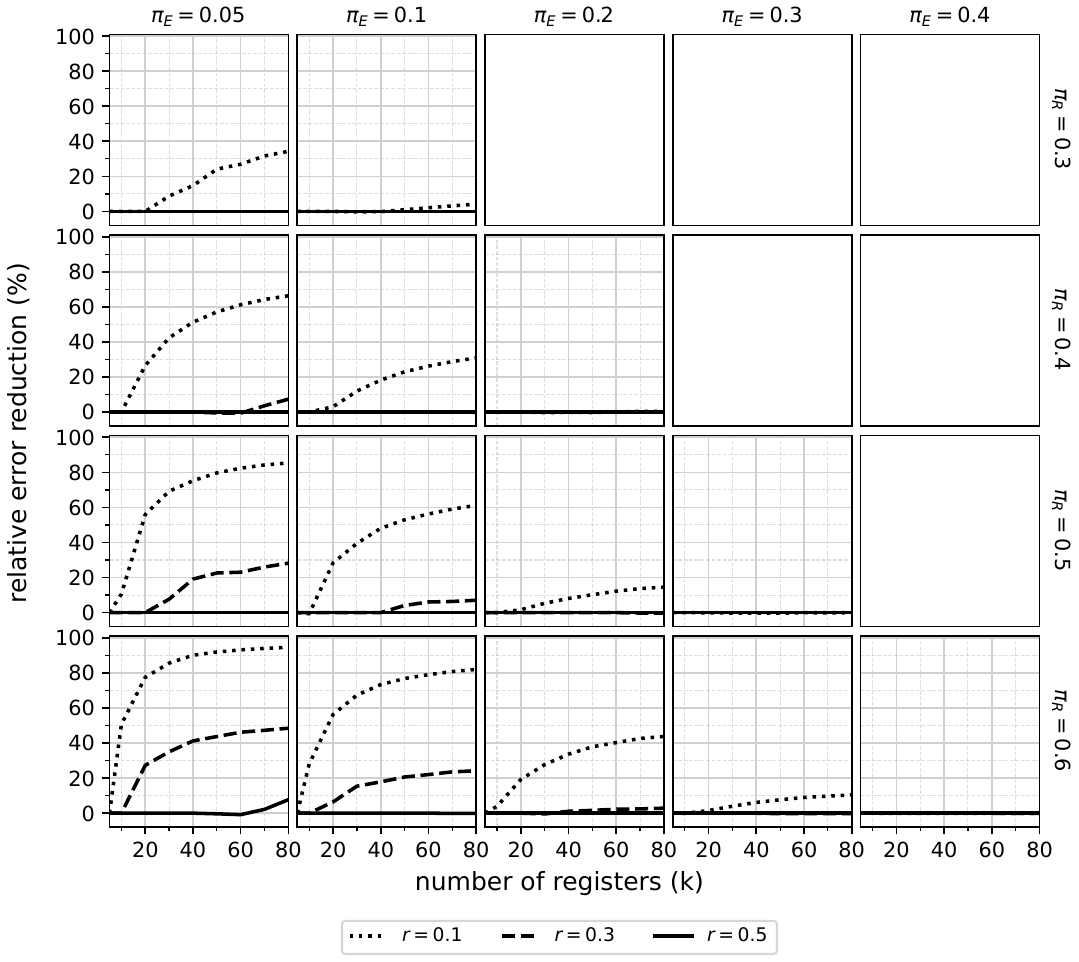}
    \caption{Relative reduction of error (RER) with $N_E=1\,000\,000$ and higher $\pi_R$. Combinations with $\pi_R-\pi_E < 0.2$ were not calculated.}
    \label{fig:RER}
\end{figure}

As automatic correction using the SoL seems not possible with $\pi_R \leq 0.2$, higher parameter settings were tested. Figure \ref{fig:RER} shows RER for $\pi_R \in \{0.3, 0.4, 0.5, 0.6\}$. The results indicate again that automatic classification is almost impossible even under best circumstances ($r=0.1$) if $\pi_R-\pi_E \leq 0.2$. Furthermore, as $k$ increases, sublinear growth can be observed. The problems caused by high values of $r$ and small differences between $\pi_R$ and $\pi_E$ therefore cannot be resolved by increasing $k$.

\begin{figure}
    \centering
    \includegraphics[width=1\linewidth]{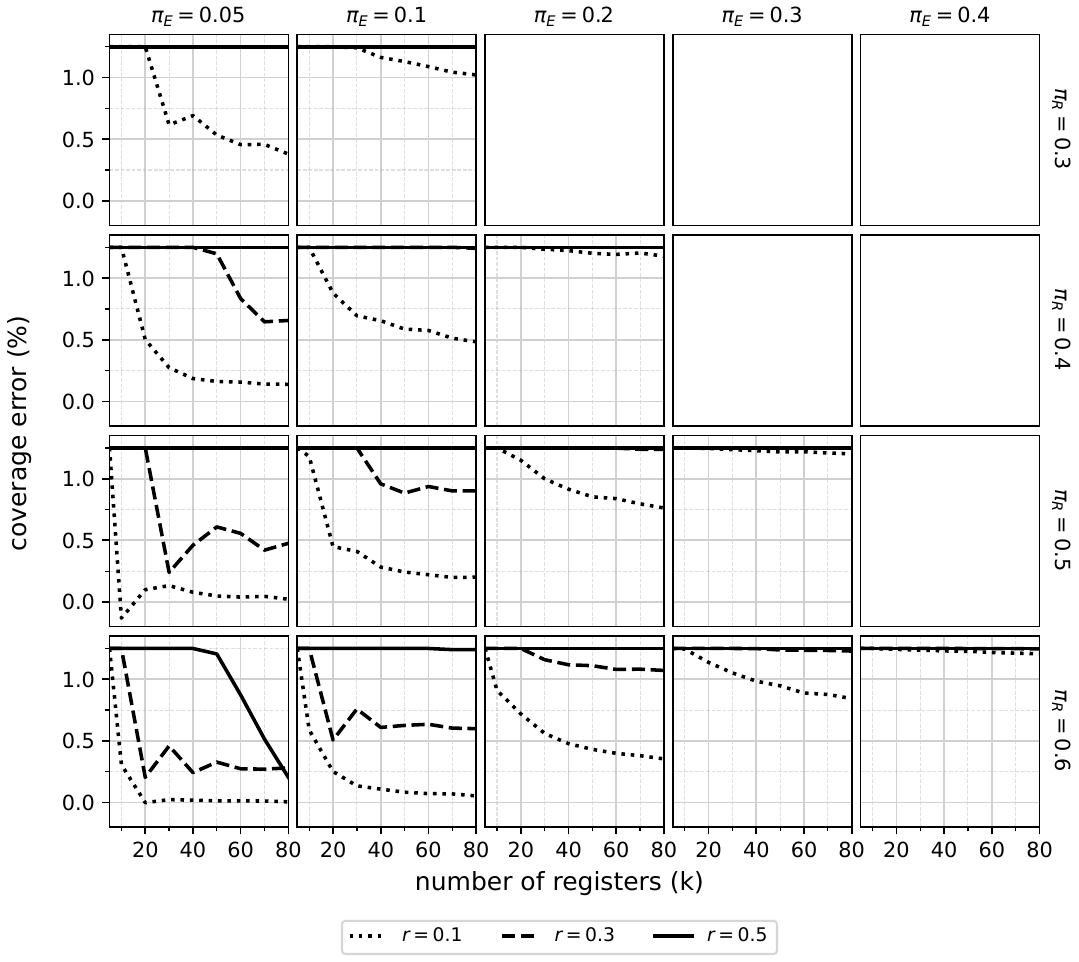}
    \caption{Coverage error with $N_E=1\,000\,000$. Combinations with $\pi_R-\pi_E < 0.2$ were not calculated.}
    \label{fig:CE}
\end{figure}

If $r=0.3$, non-residents are becoming identifiable when $\pi_R-\pi_E \geq 0.5$. However, even in extreme parameter configurations, RER remains below 50\%. If $r=0.5$, non-residents are identifiable only in the most extreme parameter configurations. Thus, in practice, group separation appears to be impossible when $r\geq0.5$.
The corresponding coverage error is shown in Figure \ref{fig:CE}. The results agree with the findings described above. In addition, a coverage error below the German target ($CE=0.5\%$) can be observed only with large differences of  $\pi_R$ and $\pi_E$. Only in the most extreme scenario (lower left of Figure \ref{fig:CE}), the coverage error approaches zero.

\begin{figure}
    \centering
    \begin{subfigure}{0.45\textwidth}
		\centering
        \includegraphics[width=1\textwidth]{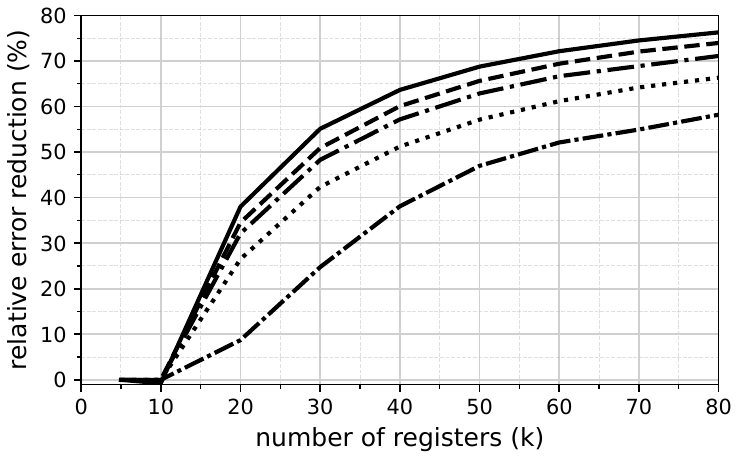}
        \caption{Relative error reduction}
        \label{fig:NE_RER}
    \end{subfigure}
    \begin{subfigure}{0.45\textwidth}
		\centering
        \includegraphics[width=1\textwidth]{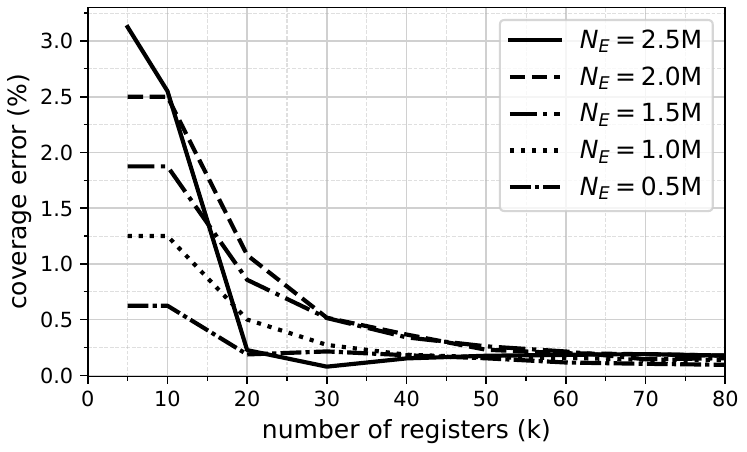}
        \caption{Coverage error}
        \label{fig:NE_CE}
    \end{subfigure}
    \caption{Error by the number of non-residents $N_E$ ($\pi_R = 0.4; \pi_E=0.05; r=0.1$).}
    \label{fig:NE}
\end{figure}

The seemingly nonmonotonic coverage errors in Figure \ref{fig:CE} (most prominent for high $\pi_R$ and low $\pi_E$), are an artefact of the signal sum $S_i$ being a discrete variable.\footnote{The real-valued probability threshold for a given number of registers $t_k$ corresponds to an integer signal threshold $\theta_k$. Because increasing $k$ may not change $\theta_k$, the coverage error may increase, since the same threshold is used for different $k$. The coverage error only decreases when $\theta_k \neq \theta_{k-1}$.} 
Figure \ref{fig:NE} shows RER and CE for different number of non-residents $N_E$ with $\pi_R = 0.4$, $\pi_E=0.05$, and $r=0.1$. This scenario was selected because it separates non-residents to some extent and may be considered plausible in some settings. As the figure shows, increasing $N_E$ increases the RER only sublinearly. The coverage error decreases more rapidly as $N_E$ increases. However, coverage error converges to about $0.2\%$ when $k \geq 50$.

\begin{figure}
    \centering
    \begin{subfigure}{0.45\textwidth}
		\centering
        \includegraphics[width=1\textwidth]{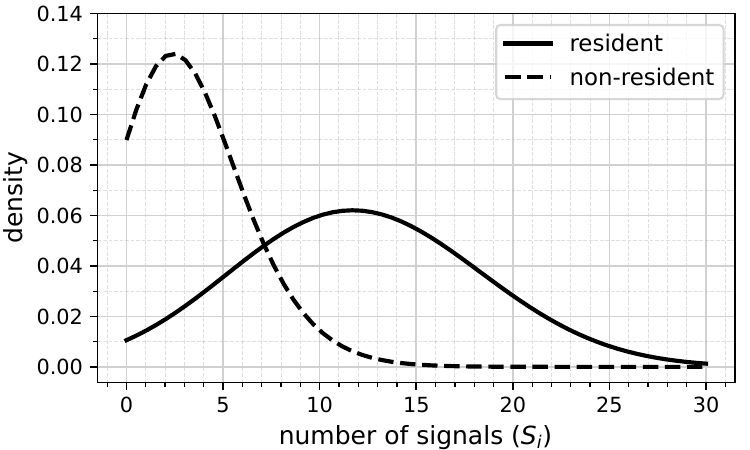}
        \caption{Gaussian kernel density}
        \label{fig:n_signals_kde}
    \end{subfigure}
    \begin{subfigure}{0.45\textwidth}
		\centering
        \includegraphics[width=1\textwidth]{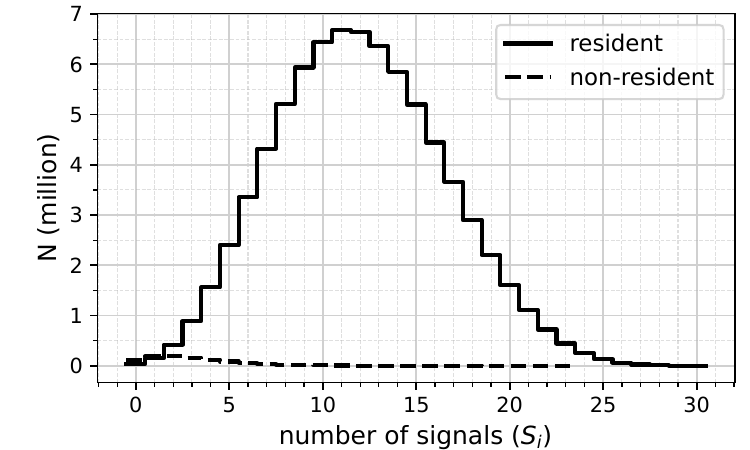}
        \caption{Absolute number of observations}
        \label{fig:n_signals_abs}
    \end{subfigure}
    \caption{Signal difference between residents and non-residents ($N_E=1\,000\,000;\\\pi_R = 0.4; \pi_E=0.05; r=0.1; k=30$).}
    \label{fig:n_signals}
\end{figure}

Figure \ref{fig:n_signals} shows the cause of this result. It contains the Gaussian kernel density estimate  (Figure \ref{fig:n_signals_kde}) and the absolute number of observations of $S_i$ (Figure \ref{fig:n_signals_abs}) when $k=30$. The density (Figure \ref{fig:n_signals_kde}) shows that the distributions for $R$ and $E$ have different means (according to the model design) but still overlap substantially. Hence, perfect group separation is not possible regardless of the number of non-residents $N_E$.

The classification challenges become more apparent in Figure \ref{fig:n_signals_abs}. It shows the large frequency differences in $S_i$ counts across nearly the entire range between residents and non-residents. Only for very low $S_i$ ($\leq1$) are non-residents the majority class. As \ref{fig:NE_RER} shows, increasing $N_E$ increases RER. For $ S_i> 1$, substantial increases in $N_E$ are needed to make non-residents the majority class.

\section{Discussion}

Even though EU legislation explicitly mentions the sign-of-life (SoL) approach as a \enquote{scientifically based modelling technique} (EU 2025/2458, Recital 28), to the best of our knowledge, no formal framework for assessing the suitability of a SoL approach before implementing it in a population census has been published to date. So far, the few documented applications of SoL approaches in censuses appear to have been undertaken either in countries with well-established administrative data systems or as empirical tests based on relatively small samples. Against this background, we hope the proposed model will give statistical agencies a useful framework for assessing the potential of such approaches and supporting informed decisions on whether and how to implement them in a population census.

If the SoL approach is used to correct coverage errors in a register-based census, the results suggest that residents must have a much higher probability of generating signals than non-residents. Furthermore, signal generation should correlate as little as possible with membership in a subpopulation (e.g., unemployed homemakers). For achieving a sufficient classification, a high number of registers is also required (the results suggest at least 40--60 registers). However, problems with register correlation and signal-generating probability can only be mitigated to a limited extent by increasing the number of registers, since accuracy and coverage error grow sublinearly with the number of registers. Uncorrelated registers should therefore be prioritised over using more registers.

If the SoL is used alongside a residency analysis, mail must be sent to a substantial portion of the population.  The problems increase when only a few signals are generated overall. In the German example, about 6\%--19\% of the population must be assessed. Under ideal conditions, most non-residents could be included in such a residency analysis. However, given the ratio of residents to non-residents, nonresponse among residents might introduce more problems than the residency analysis could solve.

The proposed framework should help assess whether a SoL approach to a population census is suitable given a country's specific institutional settings and data environment. However, the results suggest that a basic SoL is insufficient for accurately identifying non-residents in most countries to date. Because administrative registers are designed for administrative purposes, they are not designed to be statistically independent and therefore may over-represent certain subpopulations (for example, people in the labour force). In addition, most administrative processes generate few signals in the reference period to keep the burden on citizens low. Finally, using other, possibly more frequent, non-administrative signals is often difficult due to privacy concerns.

Furthermore, the extent to which administrative registers allow successful identification of residents and non-residents remains unclear ($\pi_R-\pi_E$). In particular, former residents may continue to engage in certain activities in their country of origin, such as receiving pension payments. This might be even more problematic for non-administrative signal sources as they often do not require residency at all (e.g., using public transport). The required high separation in signal probability is therefore difficult to achieve.

\section{Limitations}

The results of all simulations depend on the underlying assumptions. Therefore, the results reported here are examples given the model and the assumptions on parameter values. The main results seem quite robust to parameter settings, as the model behaves as expected under changes in parameter values. The results indicate that applying a SoL correction to a register census may require more critical assumptions, as the literature seems to suggest so far. Since the model is simple to run, any reader can substitute parameters that seem more appropriate for other constellations.

If the proposed class of distributional models, even with such extensions, is considered too simple, a detailed microsimulation of administrative registers may be employed instead (see, for example, \cite{SchnellWeiand2026d} and \cite{SchnellWeiand2023}). However, the additional realism offered by microsimulation comes at the cost of substantially more parameters. These parameters must be estimated from empirical data, which, based on our experience with microsimulation, are often difficult to obtain for detailed population-level modelling.

The model introduced does not address the problem of identifying the location of usual residence within the country. Except for the Estonian SoL, this problem is barely addressed by other current SoL designs. Furthermore, the model does not address problems at the boundary of the reference period. Since the reference period is typically one year, changes of residency closer to the reference date will be harder to detect.

\section{Conclusion}
We introduced a simple and flexible framework for evaluating and planning a SoL approach in a census. It can be readily adapted to country-specific jurisdictions and database details. As an application of the framework, we used parameter settings which seem plausible for our use case, Germany.

The results show that successfully applying a Sign-of-Life (SoL) approach relies on several assumptions that must be empirically tested before implementation. These include not only a sufficient number of registers but also the requirement that correlations between registers should be as low as possible. Of particular importance is the difference in the probability of generating a signal in a given register between residents and non-residents.

As the simulation results indicate, sufficiently accurate classification of residents and non-residents appears feasible only when signal probabilities differ substantially, there are many registers, and correlations between registers are low. These conditions should therefore be assessed using a large sample before SoL-based corrections are applied.

If these assumptions are not met, the SoL approach may not provide an adequate basis for census correction. Moreover, if municipal financial allocations depend on census results, a detailed account of the extent to which these assumptions are empirically satisfied will be essential to reduce the risk of legal challenges by municipalities or to provide a sound basis for responding to them.

A more general formal framework than that introduced here can help identify what additional empirical information is needed to develop more detailed models and evaluate more elaborate SoL approaches, for example, by incorporating signal weights, exploiting timestamps, or using mixture models to distinguish between different types of non-resident populations. However, the source code provided in Appendix \ref{sec:code} can be used for back-of-the-envelope calculations to assess whether the information available in administrative registers is sufficient to distinguish between resident and non-resident populations. We therefore hope that the framework presented here is a useful first tool for evaluating SoL approaches before their implementation in censuses.

\subsection*{Acknowledgements}

We thank Rainer Lenz for comments on earlier draft. Grammarly was used to support proofreading and language editing. Qwen 3 30B A3B Instruct 2507 and ChatGPT were used for translating from the Estonian and the Italian language.

\subsubsection*{Author contributions}
RS: Idea, conceptualisation, initial research,  first models, programs and analyses, parametrisation, project management, writing and final editing.\\
SW: Literature research, programming, parametrisation, simulation, data analysis, graphics, first draft and final editing. 

\subsection*{Statements and Declarations}

\subsubsection*{Ethical considerations}
Ethical approval was not required. No data has been collected for this paper.

\subsubsection*{Conflicting interests}
The authors declare no potential conflicts of interest regarding the research, authorship, and/or publication of this article.

\subsubsection*{Funding statement}
The authors received no funding for this study.

\subsubsection*{Data and program availability}
The simulation used no external data. A working simulation code is contained in the Appendix. For the results reported here, a slightly optimised multiprocessor code was used, which is available on request.

\bibliography{references}

\appendix 
\clearpage

\section{R Code of a Minimal Working Example} \label{sec:code}

\begin{lstlisting}
library(wrswoR)                                          # Fast weighted sample

# Helper function
prediction_outcome <- function(truth, prediction, threshold) {
  data.frame(
    TP = sum(truth == TRUE  & prediction == TRUE ),
    TN = sum(truth == FALSE & prediction == FALSE),
    FN = sum(truth == TRUE  & prediction == FALSE),
    FP = sum(truth == FALSE & prediction == TRUE ),
    threshold = threshold
  )
}

# Primary function
sim_sol <- function(P, N_E, n_train, k, r, pi_R, pi_E) {

  # Initialise population
  df <- data.frame(                                     
    resident = c(rep(FALSE, N_E), rep(TRUE, P-N_E)),    # True residency status
    rZ_i = rnorm(P) * sqrt(r),                     # Individual-specific factor
    S = 0L                                       # Sum of signals (L = integer)
  )

  # Generate k signals
  for(nk in 1:k) {                                         
    U_ij <- df$rZ_i + rnorm(P) * sqrt(1 - r)  # Adding register-specific factor
    df$S <- df$S + c(qnorm(1-pi_E) < U_ij[1:N_E],         # Signal non-resident
                     qnorm(1-pi_R) < U_ij[(N_E+1):P])         # Signal resident
  }
  
  # Draw training sample and estimate logistic regression model
  train <- df[sample_int_crank(P, n_train, max(df$S) - df$S + 1), ]
  model <- glm(resident ~ S, data = train, family = binomial()) 
  
  # Grid search optimal accuracy threshold
  train$p <- predict(model, type = "response")
  grid <- do.call(rbind, lapply(seq(0, 1, 0.001), function(t) 
    prediction_outcome(train$resident, train$p > t, t)))
  
  # Select the highest threshold with the highest accuracy
  grid$accuracy <- (grid$TP + grid$TN) / n_train
  t <- max(grid[grid$accuracy == max(grid$accuracy), "threshold"])
  
  # Predict residency status using the estimated model
  df$prediction <- predict(model, newdata=df, type="response") > t
  prediction_outcome(df$resident, df$prediction, t)
}

# Example setup
sim_sol(80e6L, 1e6L, 10e3L, 30L, 0.1, 0.4, 0.05)                 
\end{lstlisting}

\end{document}